\documentclass[journal,onecolumn]{IEEEtran}
\IEEEoverridecommandlockouts

\usepackage[utf8]{inputenc}

\usepackage{mathtools, amssymb} 

\usepackage{cite}
\usepackage{xspace} 

\usepackage[table,dvipsnames]{xcolor}
\usepackage{graphicx}
\usepackage{placeins} 

\usepackage[bookmarks=false]{hyperref}

\usepackage{silence}
\usepackage[font=footnotesize]{subfig}
\usepackage{caption}
\usepackage[printonlyused,nohyperlinks]{acronym}

\makeatletter
\DeclareRobustCommand*{\IEEEauthorrefmark}[1]{%
  \raisebox{0pt}[0pt][0pt]{\textsuperscript{\footnotesize #1}}%
}
\makeatother

\title{Practical Evaluation of Distributed Multi-Party Online Gaming with Multi-Access Edge Computing}

\author{%
    \IEEEauthorblockN{Rita Ingabire\IEEEauthorrefmark{1,2}, Antonio Bazco-Nogueras\IEEEauthorrefmark{3,4}, Vincenzo Mancuso\IEEEauthorrefmark{2,5}}\\
    \IEEEauthorblockA{\it\small\IEEEauthorrefmark{1}Universidad Carlos III de Madrid, Madrid, Spain\\
    \IEEEauthorrefmark{2}IMDEA Networks Institute, Madrid, Spain\\
    \IEEEauthorrefmark{3}CEIT-Basque Research and Technology Alliance (BRTA), Donostia / San Sebastián, Spain\\
    \IEEEauthorrefmark{4}Universidad de Navarra, Tecnun, Donostia / San Sebastián, Spain\\
    \IEEEauthorrefmark{5}University of Palermo, Palermo, Italy}%
    
}
\date{November 2025}

\begin{document}
\pagestyle{empty}
\maketitle

\section{Abstract}
We investigate the feasibility of delivering distributed online multi-party gaming experiences over wireless networks using Multi-access Edge Computing (MEC) architectures. To examine how network constraints affect gameplay, we deploy game engines across multiple Edge servers in an Edge emulation platform, AdvantEDGE. We use the web version of the game Pong to evaluate the possibilities and challenges of edge-based distributed gaming. We compare the edge implementation with a centralized Cloud version of the same game. Across three trials, we measure frame lag, paddle hit rate, and agreement between recorded player views. As latency and jitter increase, Edge maintains lower recorded frame lag and higher hit rates than Cloud. Under severe asymmetric latency, however, the two Edge browsers record different ball directions and scores. The corresponding Cloud states remain consistent. A separate mobility demonstration shows that gameplay can continue after a change of Edge location. These preliminary results show the potential of distributed Edge gaming while identifying a need to improve synchronization between Edge servers.

\section{Introduction}

\begin{figure}[h]
    \centering
    \includegraphics[trim=37bp 14bp 0bp 68bp, clip, width=0.85\linewidth,height=0.25\textheight,keepaspectratio]{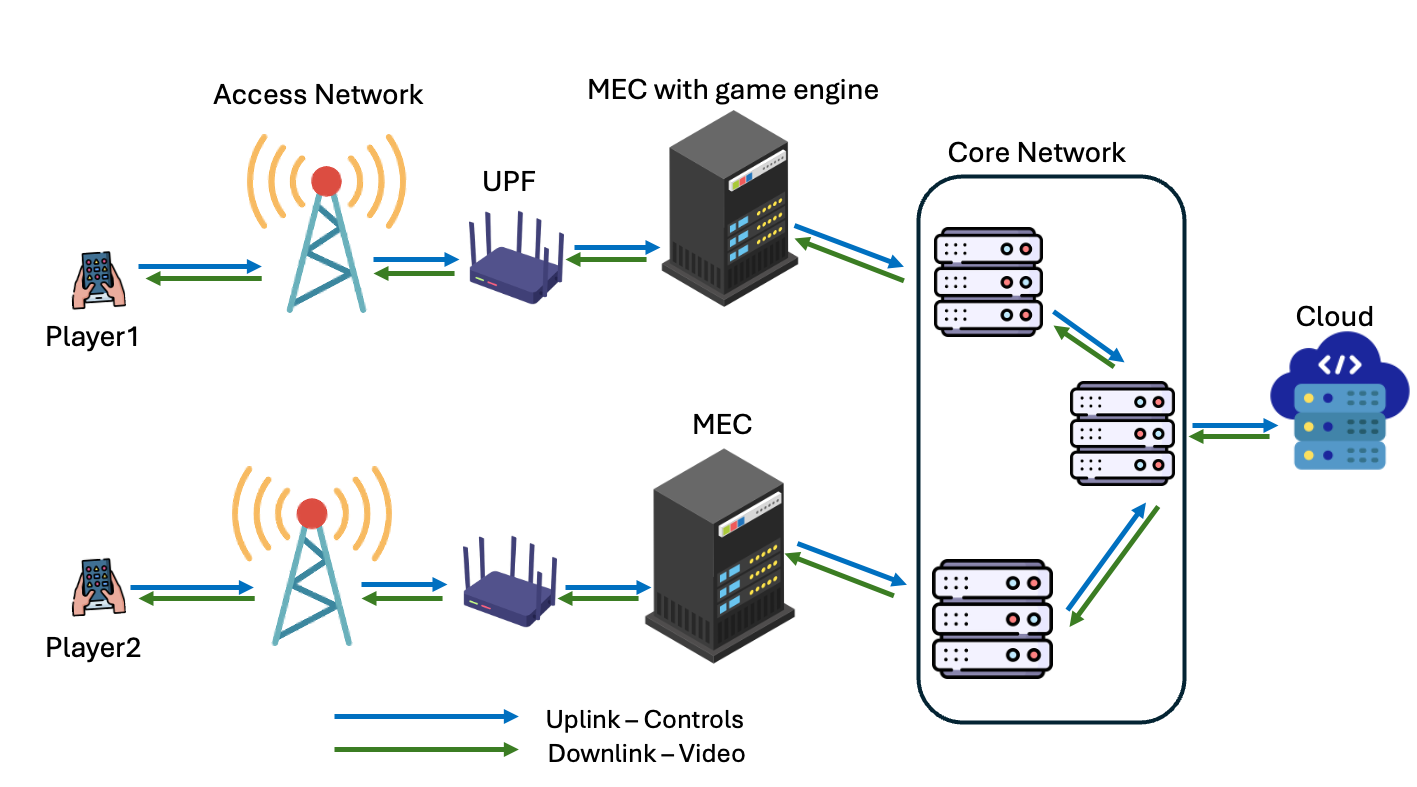}
    \caption{Cloud--Edge continuum architecture with game functions near Player 1 and shared game state maintained in the Cloud.}
    \label{fig:cloud_gaming}
\end{figure}

Online gaming imposes tight constraints on latency, throughput, and computation. In centralized Cloud gaming, one Cloud game server maintains the shared game state. Player commands and game updates travel between the players and that server. The network path therefore affects how quickly the game responds to a player's actions. Longer paths can delay the game displayed to the player.
Edge computing is considered one of the main enablers for online gaming by bringing game processing closer to players to reduce network delay.  Cloud--Edge continuum approaches use this proximity by moving some game functions to the Edge~\cite{cai2014toward,lin2016cloudfog,tsipis2019cloud,robaina2023gote}. Figure~\ref{fig:cloud_gaming} illustrates this arrangement. The central Cloud server maintains the shared game state. One \ac{MEC} hosts game engine functions near Player 1. If Player 1 only plays a single-player game, then it can do so at low latency with the game initiated by the cloud but all subsequent actions controlled by the serving \ac{MEC}. In multiplayer games {Player 1 playing against Player 2}, the cloud may initiate the game and pair the players. Player 1's command travels through the access network and the \ac{UPF} to the serving \ac{MEC}. The \ac{MEC} processes the command and sends an update through the core network to the Cloud. The Cloud updates the shared game state and sends the result to the \ac{MEC} serving Player 2. Player 2 receives the update through its access network. This places some processing near Player 1, but the shared game still depends on communication with the cloud. The \ac{MEC} server with the game engine is not "local" to all players. 

To address this problem, in this paper, we adopt the pure Edge architecture proposed in~\cite{Olliaro2024}. The authors propose an online gaming setup, where the Cloud is removed from the game path.  Players connect to game engines on different Edge servers, with each player selecting the nearest \ac{MEC} server. The Edge servers must also keep their game states synchronized while players are active. This requires frequent communication between the players' Edge servers so that every player action and game event is propagated and reconciled across the network. Secondly, when a player moves and is handed over to a new access point connecting to a new Edge server, the desired architecture must transfer both the user’s session and the game state, without introducing lag or inconsistencies. Achieving this level of coordination and responsiveness across distributed Edge servers is a significant technical challenge, and it is important to overcome it for delivering a seamless gaming experience in \ac{B5G} networks.

The theoretical model in~\cite{Olliaro2024} identifies conditions under which distributed Edge gaming can reduce delay. A practical implementation is needed to examine how network conditions affect the game delivered to each player. This study implements the architecture in an emulated network and compares it with centralized Cloud gaming.

The main research question driving this work is: \emph{How do distributed \ac{MEC} architectures compare to centralized cloud gaming in maintaining quality of experience under varying network conditions in \ac{B5G} networks?}
To address the main research question, we deploy Cloud and Edge versions of the same Multi-Party game within an emulated \ac{MEC} environment. We examine how changing network characteristics affects gameplay in both architectures. A separate mobility demonstration examines whether gameplay can continue after a change of Edge location.
Across three trials, increasing latency and jitter produce higher recorded frame lag and lower paddle hit rates in Cloud than in Edge. Under severe asymmetric latency, however, the recorded Edge views show different ball directions and scores. The corresponding Cloud states remain consistent. These findings show that lower recorded lag and higher hit rates do not by themselves establish a consistent shared game. The separate mobility demonstration shows that gameplay can continue after a change of Edge location.

The main contributions of this paper are as follows:

\begin{enumerate}
    \item \textbf{Distributed Gaming Architecture:} We implement pure Edge gaming in an emulated \ac{MEC} network using AdvantEDGE. Each player connects to a different Edge server. The servers exchange player inputs and calculate the game state without a central Cloud game server.
    \item \textbf{Architecture Evaluation:} We compare centralized Cloud and distributed Edge versions of the same game across three trials. The experiments vary latency, jitter, and requested throughput settings. We measure frame lag, paddle hit rate, and disagreement between recorded player views to examine how network conditions affect gameplay.
    \item \textbf{Mobility Ability:} We use AdvantEDGE's Mobility Group Manager to demonstrate that gameplay can continue after a player changes Edge location. 
\end{enumerate}

\section{Related work}
Interest in moving game computation closer to players has grown, supported by the rise of Edge servers. Early efforts were hardware-based. One such attempt was made by~\cite {cai2014toward}, who proposed a cloudlet-assisted multiplayer cloud gaming system. The cloud game server handled video encoding, while players decoded and shared videos with peers.~\cite{lin2016cloudfog} introduced "supernodes" positioned between the cloud and end users. Cloud servers generated the initial game state, and these intermediate fog servers handled game updates. Players in the same game session were grouped under a common fog server, chosen using a reputation-based process. Another approach from~\cite{tsipis2019cloud} partitioned the virtual game world into multiple clusters, each maintained by a different cloud server. When any server became overloaded, part of its workload moved to a fog node. Robaina et al.~\cite{robaina2023gote} used the Cloud to start the game session and Edge rendering servers to deliver gameplay streams through Real-Time Protocol.  An orchestrator managed virtual nodes, and a discovery module enabled client–server pairing. A separate line of work introduced Edge support for Virtual Reality: \cite{shi2019edgeVR} used an edge-enabled 4G system to deliver video streams matched to the player's field of view. For Virtual Reality over 5G, \cite{sun2022enabling} used a fog server for graphics processing. A controller monitored air-interface parameters and communicated with both the fog server and access networks to choose suitable video configurations.

Sandboxing, task sharing, and resource leasing have also been used to support gaming at the Edge. To support multiple concurrent games at the Edge,~\cite{zhang2019improving} used sandboxing, running separate games in isolated virtual nodes on the same Edge machine. Players requested a game from the cloud, which redirected the session to the nearest Edge location. A task-sharing scheme is presented in~\cite{zhang2019tame}, where mobile users offload parts of client-side game computation to nearby devices or to the game server, thereby reducing the local energy cost.~\cite{huedo2021opportunistic} took a different route by leasing bare-metal Edge resources, installing and configuring them to act under a cloud management system capable of delivering online games. ~\cite{edgegap2024} deployed Edge servers in data centers close to players, showing improvements in peer-to-peer games.

Cloud--Edge approaches also distribute rendering and game state processing across the network. For example,~\cite{zhang2017towards} explored splitting responsibilities so that Edge servers performed local view changes, while the cloud processed global state updates. Jaya et al.~\cite{jaya2021minimizing} placed foreground rendering on the Edge while background rendering stayed in the cloud, reducing the chance of rejected play requests. De Giovanni et al.~\cite{de2022revamping} proposed a distributed engine in which game-engine modules were placed across the network. For example, the rendering module operated on Edge servers to stay close to the user. Finally,~\cite{he2024cerender} propose a cloud–edge collaborative rendering model where the cloud handled resource scheduling, scene logic, and shared rendering data, while the Edge server focused on peer-to-peer streaming with users.

This paper, in contrast, implements pure Edge gaming based on~\cite{Olliaro2024}. Each serving Edge server runs a full game simulation. The servers exchange player inputs and calculate the game state without a central Cloud game server. 
%

%

\section{General Distributed Online Gaming Architecture}

\subsection{Theoretical Framework}
\begin{figure}[!h]
    \centering
    \includegraphics[trim=15ex 0ex 32ex 0ex, clip, width=0.85\linewidth,height=0.27\textheight,keepaspectratio]{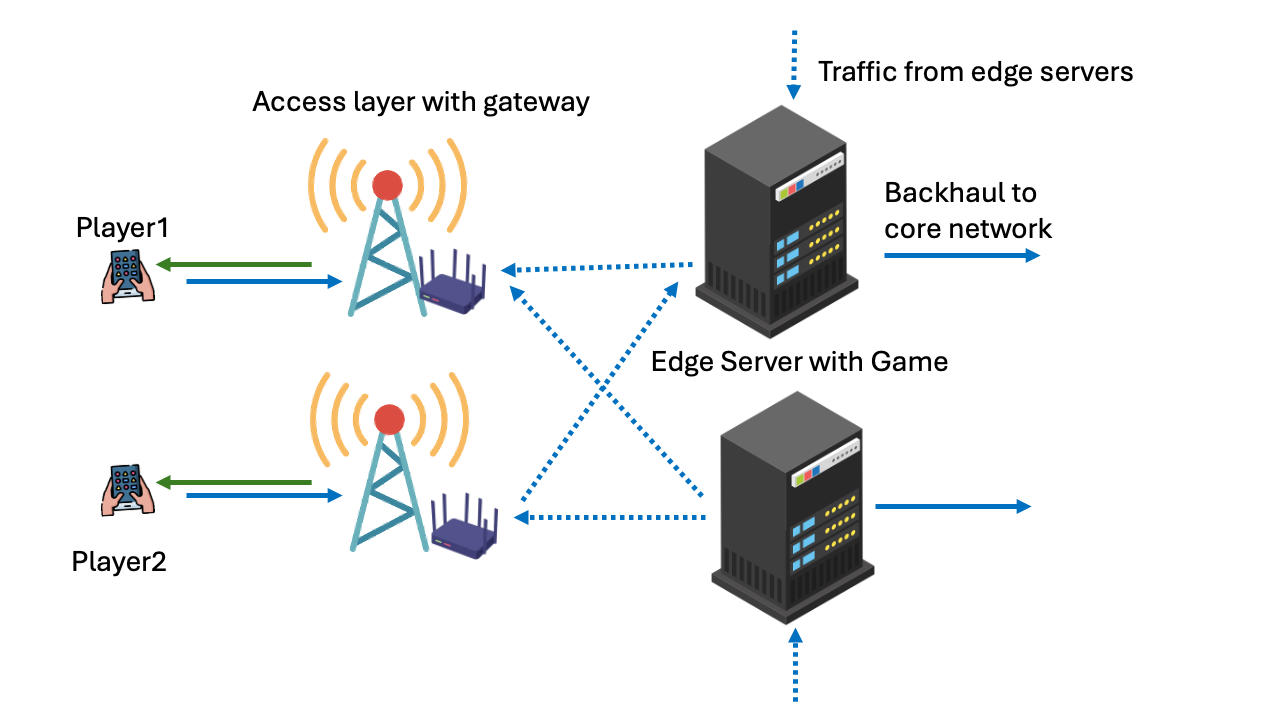}
    \caption{Proposed theoretical model by \cite{Olliaro2024}.}
    \label{fig:dileta_model}
\end{figure}

The theoretical framework developed in~\cite{Olliaro2024} examines distributing game processing across Edge servers, as shown in Figure~\ref{fig:dileta_model}. The Edge servers host the game in a \ac{VNF} and process user actions. There is no central gaming server. Players reach these game functions through the access network and the \ac{UPF}. The \ac{UPF} is considered transparent to the game players. When players served by different Edge servers interact, the servers exchange their commands. The servers update the games for all the players using these commands. Rendered scenes and audio or video streams do not need to pass between the Edge servers. The authors study the effect of buffer sizes and latency on success probability under different load scenarios. Their results show that Edge gaming can outperform Cloud gaming, but it depends on network delay, server capacity, and load.

\subsection{Edge Emulation Environment AdvantEDGE}
To test the key ideas of~\cite{Olliaro2024}, we use AdvantEDGE~\cite{AdvantEDGE}, an Edge Emulation Environment. Applications run in Docker containers managed by Kubernetes. This allows us to place game servers at chosen network locations and control their communication paths. The experiment controller uses the Sandbox Control \ac{API} to read the active topology. The platform also implements the following \ac{ETSI} standards: \ac{MEC} 011 (Edge Platform Application Enablement)~\cite{ETSI_MEC011}, \ac{MEC} 012 (Radio Network Information \ac{API})~\cite{ETSI_MEC012}, \ac{MEC} 013 (Location \ac{API})~\cite{ETSI_MEC013}, \ac{MEC} 021 (Application Mobility Service)~\cite{ETSI_MEC021}, and \ac{MEC} 030 (V2X Information Service)~\cite{ETSI_MEC030}. Of particular relevance to mobility is the Location \ac{API}, which reports where a device is connected as it moves through the network.

For state transfer, AdvantEDGE provides a proprietary application state transfer service~\cite{AdvantEDGE2025}. Edge application instances register with a \emph{Mobility Group}. The Mobility Group Manager identifies when state transfer is needed and coordinates the transfer between the applications. The default policy to initiate state transfer is the minimum hop count.AdvantEDGE also allows for connection to external apps using ingress and egress mapping, which connects the external game browsers to the emulated network.

\section{Multi-Party Game Implementation}
We utilise the same two-player Pong game in Cloud and Edge architectures in AdvantEDGE. The classic computer game Pong~\cite{computinghistory_pong} simulates the game of table tennis. The game features two paddles, a moving ball across the screen, and a scoreboard. Each player controls one of the paddles and uses it to hit the ball. A missed return gives the other player a point. Both the cloud and edge pong versions use the web implementation of Pong~\cite{straker2016pong,computinghistory_pong}. WebSockets carry messages between browsers and game servers~\cite{ferreira2025websockets}. Each browser connects through an ingress port that assigns it a player and serving application.

\subsection{Mobility Feasibility}
\begin{figure}[h]
    \centering
    \includegraphics[width=0.80\linewidth]{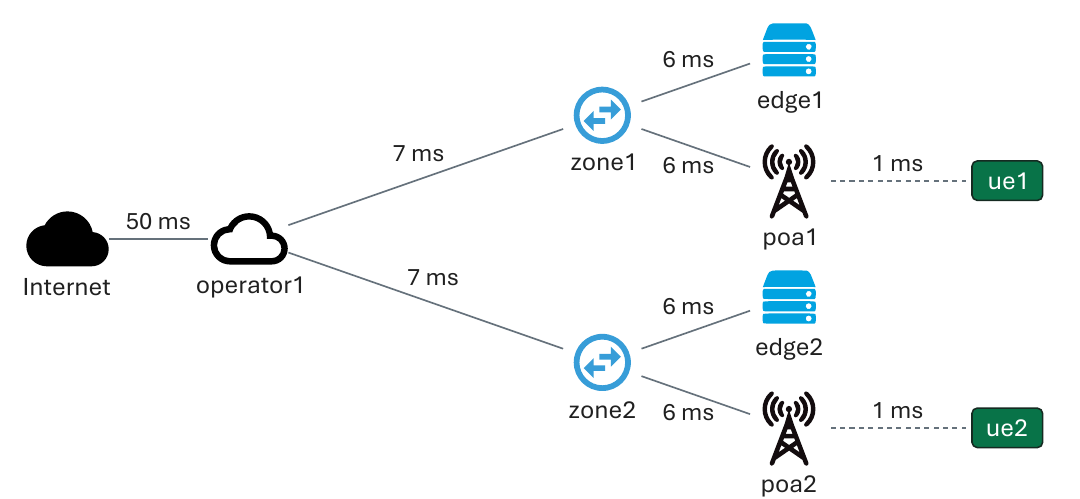}
    \caption{Edge mobility feasibility scenario in AdvantEDGE.}
    \label{fig:pong_AdvantEDGE}
\end{figure}

To demonstrate whether gameplay can continue if a player moves to a new Edge location during the game, we set up the scenario in Figure~\ref{fig:pong_AdvantEDGE}inside AdvantEDGE. \ac{UE}1 connects through \ac{POA}1 to edge-app1. \ac{UE}2 connects through \ac{POA}2 to edge-app2. Both applications belong to one Mobility Group. A mobility event triggered in the event scenario moves \ac{UE}1 to \ac{POA}2.  

\begin{figure}[h]
\centering
    \captionsetup[subfloat]{width=0pt,margin=0pt}
    \subfloat[Latency on edge2 when user1 moves to access point 2]{%
        \includegraphics[height=5.5cm]{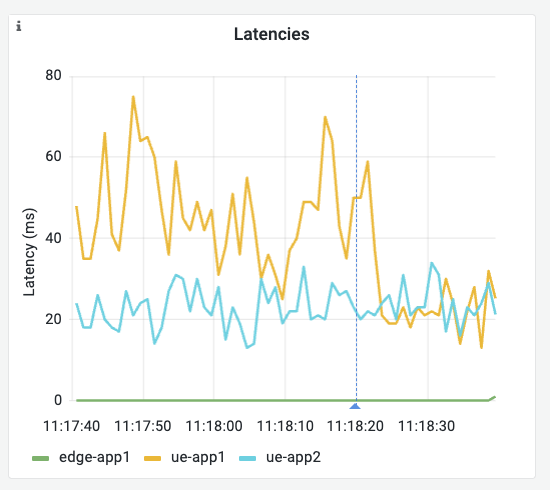}%
        \label{fig:lat_mobility_event}
    }
    \hspace{0.025\linewidth}
    \subfloat[Throughput on edge2 when user1 moves to access point 2]{%
        \includegraphics[height=5.5cm]{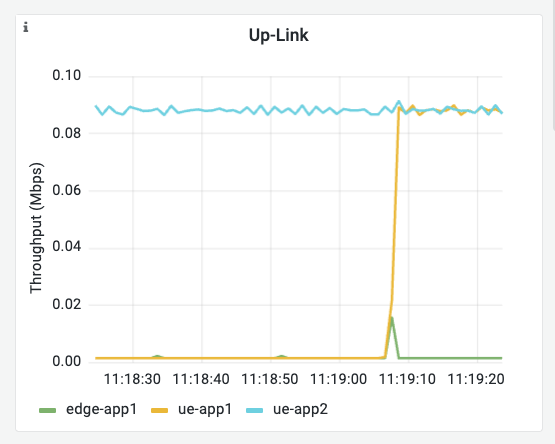}%
        \label{fig:thru_mobility_event}
    }
    \caption{Latency and throughput monitoring in AdvantEDGE for the PONG game.}
    \label{fig:results_advantedge}
\end{figure}

The AdvantEDGE dashboard shows the corresponding network changes in Figure~\ref{fig:results_advantedge}.  Moving \ac{UE}1 to \ac{POA}2 changes its path to edge-app2. The dashboard also shows the traffic changes during the move.

\subsection{Cloud and Edge Scenario Comparison}
\begin{figure}[h]
    \centering
    \includegraphics[width=0.80\linewidth]{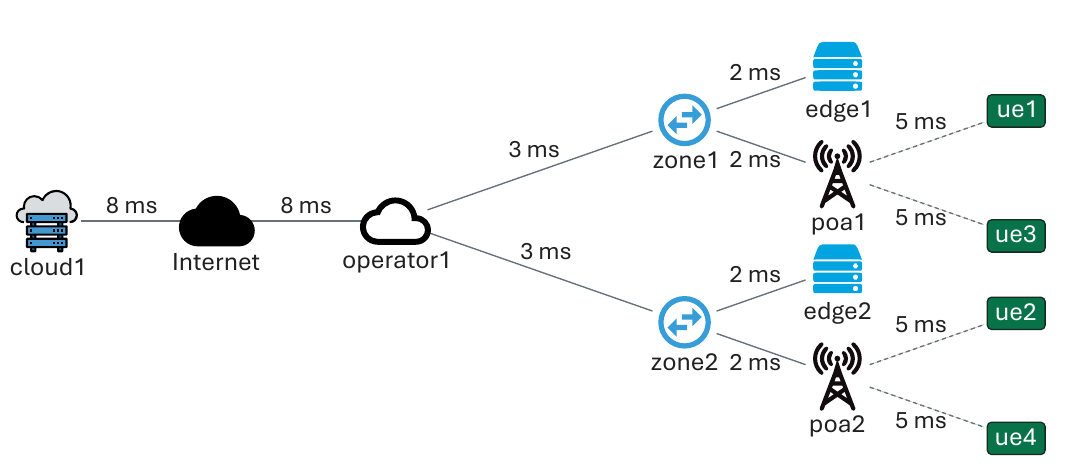}
    \caption{Combined Cloud and Edge scenario for the three-trial comparison.}
    \label{fig:pong_cloud_edge}
\end{figure}

Figure~\ref{fig:pong_cloud_edge} shows the combined scenario used to compare Cloud and Edge gaming under different network conditions. The Cloud game uses two browsers connected to one Cloud server. Cloud Browser 1 connects through \ac{UE}1 and controls P1. Cloud Browser 2 connects through \ac{UE}2 and controls P2.

The Edge game uses another two browsers connected to separate Edge servers. Edge 1 Browser connects through \ac{UE}3 to Edge 1 and controls P1. Edge 2 Browser connects through \ac{UE}4 to Edge 2 and controls P2.

In both games, each browser displays both paddles, the ball, and the scores. Each browser automatically controls its assigned paddle using the latest ball position received from its serving server. The automation timer is set to 60 updates per second. The Cloud and Edge server game timers are also set to 60 updates per second.

\subsubsection{How the Cloud Game Runs}
Cloud Browser 1 sends P1's paddle position through \ac{UE}1 to the Cloud server. Cloud Browser 2 sends P2's paddle position through \ac{UE}2 to the same server. The Cloud server stores the latest position received from each browser. On each game timer update, the Cloud server uses these positions to calculate the ball movement and scores. The Cloud server then increments its frame number and sends the resulting game state to both browsers. This state contains both paddle positions, the ball position and velocity, both scores, and the frame number. Finally, each browser draws the received game state. 

\subsubsection{How the Edge Game Runs}
In the edge game, we have two game servers, one for each player. Edge 1 Browser sends P1's paddle position through \ac{UE}3 to Edge 1. Edge 2 Browser sends P2's paddle position through \ac{UE}4 to Edge 2. Edge 1 labels P1's paddle position with its current frame number and forwards it to Edge 2. Edge 2 also labels P2's paddle position with its current frame number and forwards it to Edge 1.
Each Edge server waits until both paddle positions are available for its current frame. The server then uses those positions to calculate the ball movement and scores in its copy of the game. After this calculation, the server increments its frame number. Edge 1 sends its new game state to Edge 1 Browser. Edge 2 also sends its resulting game state to Edge 2 Browser. Each edge game browser then draws the new state from its serving Edge server.

\section{Measurement Methodology}
We compare Cloud and Edge versions of Pong across three trials. Each trial follows three phases: latency testing, jitter testing, and throughput testing. Each phase starts at baseline and progresses through six network settings, called steps. Step 0 is the baseline. Steps 1 to 5 increase the characteristic being tested while the other two remain unchanged. The controller schedules step changes every three minutes. The games pause while AdvantEDGE applies each change. After step 5, the network returns to baseline for the next phase. Completing all three phases ends one trial. The experiment controller requests network changes through the AdvantEDGE \ac{API}. Table~\ref{tab:qos_steps} lists the requested settings.

\begin{table}[h]
\centering
\caption{Requested Cloud and Edge network parameters.}
\label{tab:qos_steps}
\fontsize{11}{14}\selectfont
\renewcommand{\arraystretch}{1.15}
\setlength{\tabcolsep}{10pt}
\begin{tabular}{ccccccc}
\hline
\textbf{Step} & \multicolumn{2}{c}{\textbf{Latency (ms)}} & \multicolumn{2}{c}{\textbf{Jitter (ms)}} & \multicolumn{2}{c}{\textbf{Throughput (Mbps)}} \\
 & Cloud & Edge & Cloud & Edge & Cloud & Edge \\
\hline
0 & 52 & 28 & 48 & 12 & 8 & 8 \\
1 & 72 & 48 & 58 & 22 & 20 & 20 \\
2 & 102 & 78 & 78 & 42 & 32 & 32 \\
3 & 160 & 160 & 113 & 71 & 44 & 44 \\
4 & 200 & 200 & 128 & 96 & 56 & 56 \\
5 & 250 & 250 & 146 & 130 & 68 & 68 \\
\hline
\end{tabular}
\end{table}

\subsubsection{Phase 1: Latency Testing} 
Latency increases from 52 ms \ac{RTT} for Cloud to 28 ms \ac{RTT} for Edge. Steps 0, 1, and 2 are symmetric. In steps 3, 4, and 5, 70\% of the increase above baseline is applied to the Player 1 access path. Jitter and throughput remain at baseline values.

\subsubsection{Phase 2: Jitter Testing}  
The network first returns to baseline. Normally distributed jitter then increases through six steps. Steps 0, 1, and 2 are symmetric. In steps 3, 4, and 5, 70\% of the increase above baseline is applied to the Player 1 access path. Latency and throughput remain at baseline values.

\subsubsection{Phase 3: Throughput Testing}
The network first returns to baseline. Requested throughput then increases from 8 to 68 Mbps through six symmetric steps. Latency and jitter remain at baseline. 

\subsection{Quality of Experience Metrics}
Each browser displays the complete game: P1's paddle, P2's paddle, the ball, and each player's score. In each architecture, Browser 1 belongs to P1. P1's paddle is local to this browser, and P2's paddle is remote. Browser 2 belongs to P2. P2's paddle is local to this browser, and P1's paddle is remote.


\subsubsection{Frame Lag}
In both cloud and edge, paddle position updates are sent from the server to the browser with a frame number. After drawing a game update, each browser returns its frame number to the server that sent the update. This reply is the acknowledgment. Frame lag is the difference between a comparison server's current frame and the last acknowledged frame received by that server from the browser. If the browser displays the frame that was last acknowledged, lag is zero.

Since the cloud has one central server, it compares its current frame with each browser's acknowledgment. In Edge, Edge 1 forwards P1's acknowledgment to Edge 2. Edge 2 forwards P2's acknowledgment to Edge 1. P1's view is therefore compared with Edge 2, and P2's with Edge 1. This compares each player's view with the game running for the other player.

\begin{equation}
\begin{aligned}
L_{\mathrm{Cloud},P1}&=|F_{\mathrm{Cloud}}-A_{\mathrm{Cloud},P1}|,\\
L_{\mathrm{Cloud},P2}&=|F_{\mathrm{Cloud}}-A_{\mathrm{Cloud},P2}|,\\
L_{\mathrm{Edge},P1}&=|F_{\mathrm{Edge2}}-A_{\mathrm{Edge2},P1}|,\\
L_{\mathrm{Edge},P2}&=|F_{\mathrm{Edge1}}-A_{\mathrm{Edge1},P2}|.
\end{aligned}
\end{equation}

$L$ is frame lag, measured in frames. $F$ is the current frame of the comparison server. $A$ is the last frame acknowledged by the player and received by that server.

\subsubsection{Paddle Hit Rate}
The game server adds one hit when the ball collides with a player's paddle. It adds one miss when the ball passes that player's side. The Cloud server counts hits and misses for both players. For Edge, P1's counts come from Edge 1, and P2's counts come from Edge 2. The counts start at zero at the beginning of each phase and accumulate through steps 0 to 5. Each step's hit rate uses the counts reached at the end of that step. For example, step 3 includes hits and misses from steps 0 to 3. The counts reset before the next phase.

\begin{equation}
H_{P_i}=\frac{N_{\mathrm{hit},P_i}}{N_{\mathrm{hit},P_i}+N_{\mathrm{miss},P_i}}\times100\%.
\end{equation}

$P_i$ identifies P1 or P2. $H_{P_i}$ is the player's hit rate. $N_{\mathrm{hit},P_i}$ and $N_{\mathrm{miss},P_i}$ count the player's hits and misses, respectively.

\subsubsection{Comparing the Two Player Views}
We pair the two Cloud browser records by trial, phase, step, and recorded frame number. We do the same for Edge. Cloud samples contain the state drawn for the recorded frame. An Edge browser records its displayed state when the server's measurement message arrives. That message supplies the recorded frame number for the Edge sample.

\paragraph{Paddle Position Difference}
For the same frame, we compare P1's vertical paddle position in Browser 1 with P1's position in Browser 2.  We repeat the calculation for P2's paddle. We calculate the absolute difference in pixels for both cloud and edge.

\begin{equation}
D_{P_i}=|y_{B1,P_i}-y_{B2,P_i}|,\qquad i\in\{1,2\}.
\end{equation}

$y_{B1,P_i}$ is player $P_i$'s paddle position in Browser 1. $y_{B2,P_i}$ is the same player's paddle position in Browser 2. $D_{P_i}$ is their absolute vertical difference in pixels. 

\paragraph{Ball Direction Disagreement}
We compare the ball's recorded horizontal and vertical velocities in the two browsers using the same frame. These values indicate its direction of travel. A matched sample disagrees if either velocity differs.

\begin{equation}
D_{\mathrm{direction}}=\frac{N_{\mathrm{direction}}}{N_{\mathrm{matched}}}\times100\%.
\end{equation}

$N_{\mathrm{direction}}$ is the number of matched samples with different ball directions. $N_{\mathrm{matched}}$ is the total number of matched samples. $D_{\mathrm{direction}}$ is their disagreement percentage. 

\paragraph{Score Disagreement}
We compare P1's score in Browser 1 with P1's score in Browser 2. We also compare P2's score across the browsers. A matched sample disagrees if either player's score differs.

\begin{equation}
D_{\mathrm{score}}=\frac{N_{\mathrm{score}}}{N_{\mathrm{matched}}}\times100\%.
\end{equation}

$N_{\mathrm{score}}$ is the number of matched samples with different scores. $N_{\mathrm{matched}}$ is the total number of matched samples. $D_{\mathrm{score}}$ is their disagreement percentage.

\section{Results and Analysis}
\label{results}

\subsection{Data Collection}
The server game timers run at 60 updates per second. Cloud browsers record every fifth game frame. Edge servers send a measurement message every fifth frame. Each Edge browser records its current state when that message arrives. Each browser writes every sample as one row in its CSV file. The row identifies the trial, phase, and step. It also records the active network setting. A row is removed if its network setting does not match the expected setting for its step. AdvantEDGE produces these rows while applying a new setting. After filtering, each metric is calculated separately for each trial, phase, and step. Frame lag is averaged over the recorded samples. Paddle position difference is averaged over matched browser samples. Ball direction and score disagreement are calculated as percentages of matched samples. For each of these four metrics, the three trial values are then averaged. Each trial has equal weight. Hit rate uses cumulative counts. For each player, the final recorded hit and miss counts are selected at each step in each trial. The three hit counts are averaged. The three miss counts are also averaged. These two averages are used in the hit rate formula. The reported hit rate therefore covers play from the start of the phase to the end of that step.

\subsection{Latency Results}
\begin{figure}[h]
\centering
\includegraphics[width=0.85\linewidth]{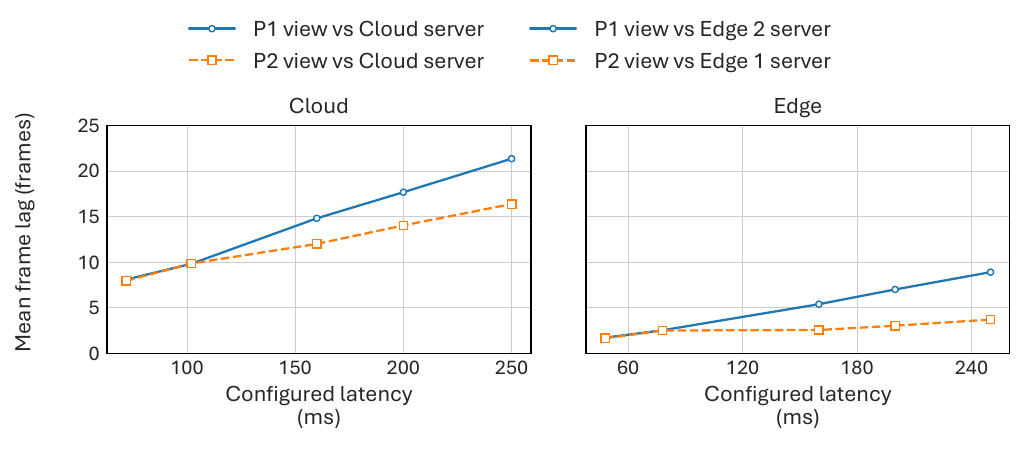}
\caption{Frame lag under increasing network latency for Cloud and Edge architectures.}
\label{fig:latency_framelag}
\end{figure}

\paragraph{Frame lag}
Figure~\ref{fig:latency_framelag} shows frame lag under increasing latency. From 72 to 250 ms, Cloud P1 frame lag rises from 8.11 to 21.36 frames and Cloud P2 from 7.97 to 16.39 frames. Edge P1 rises from 1.73 to 8.92 frames and Edge P2 from 1.66 to 3.71 frames. Edge therefore keeps the displayed games closer to the comparison servers. P1 and P2 have similar frame lag during symmetric steps 0--2. Their frame lag separates from step 3, when P1 receives the larger latency increase. At step 5, P1 is 4.97 frames further behind than P2 in Cloud and 5.21 frames further behind in Edge.

\begin{figure}[h]
\centering
\includegraphics[width=0.85\linewidth]{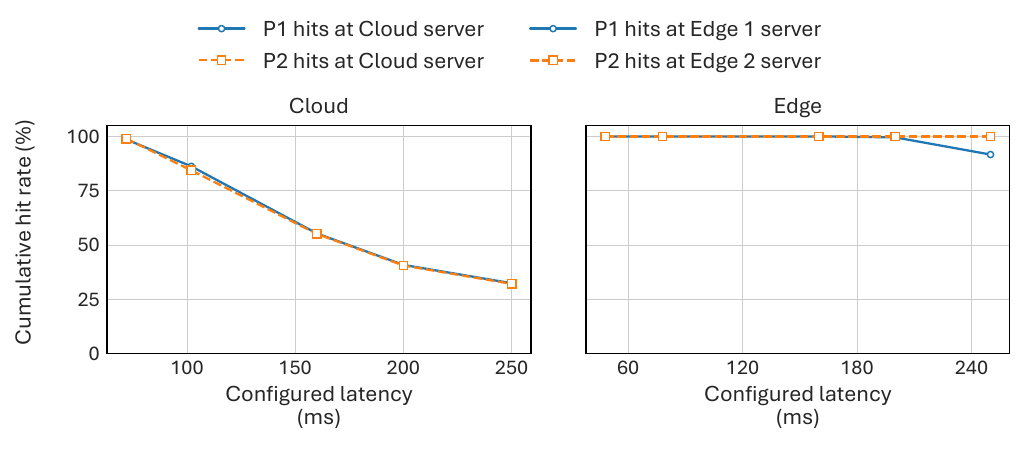}
\caption{Cumulative hit rate under configured latency.}
\label{fig:latency_hitrate}
\end{figure}

\paragraph{Paddle hit rate}
Figure~\ref{fig:latency_hitrate} shows how often each player returns the ball. Cloud P1 hit rate falls from 98.59\% to 32.33\%. Cloud P2 hit rate falls from 98.94\% to 32.03\%. The Cloud hit rates remain similar when P1 receives the larger latency increase. Edge P2 remains at 100\%. Edge P1 remains at 100\% through step 3. It reaches 99.56\% at step 4 and 91.64\% at step 5. Thus, asymmetric latency reduces the hit rate of the more impaired Edge player without reducing the other Edge player's hit rate.

\begin{figure}[h]
\centering
\includegraphics[width=0.85\linewidth]{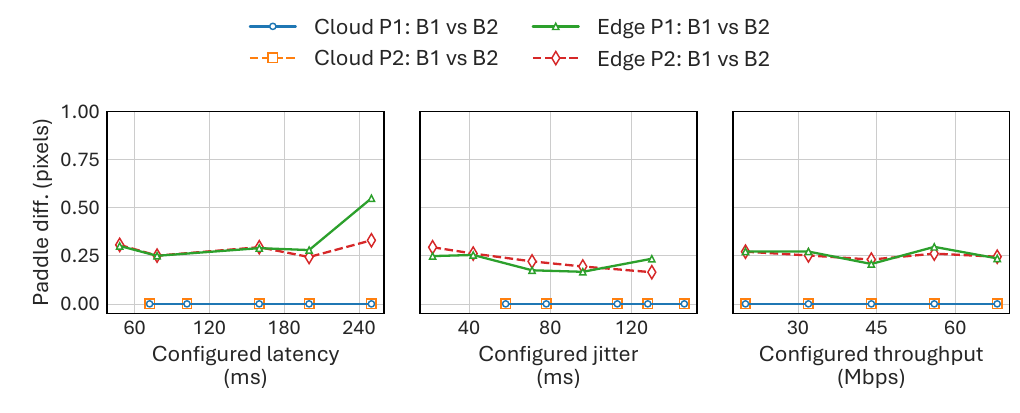}
\caption{Paddle-position disagreement between the two player views under configured latency, jitter, and throughput.}
\label{fig:paddle_position_disagreement}
\end{figure}

\paragraph{Consistency between player views}
Figure~\ref{fig:paddle_position_disagreement} compares each paddle's position in the two player views. Cloud paddle differences remain zero at every latency step. Edge paddle differences remain below one pixel. They reach 0.55 pixels for P1 and 0.33 pixels for P2 at step 5.

\begin{figure}[h]
\centering
\includegraphics[width=0.65\linewidth]{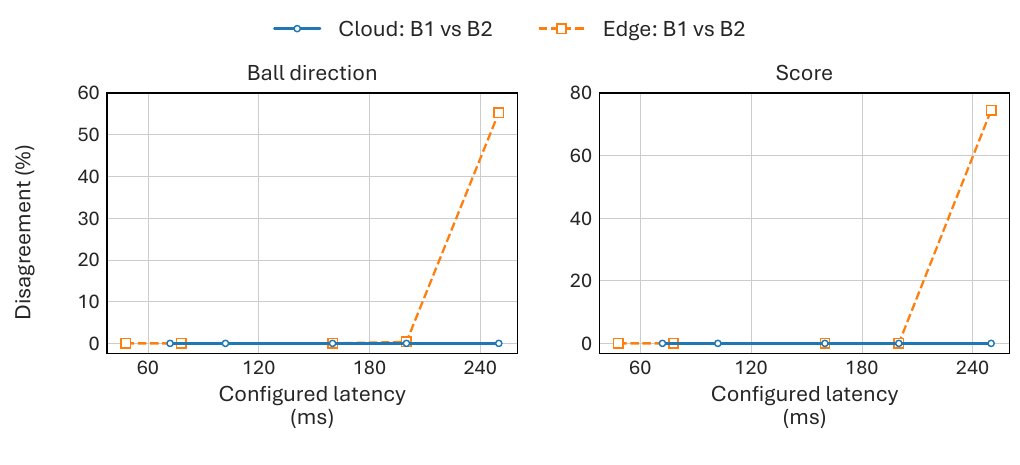}
\caption{Ball direction and score disagreement under configured latency.}
\label{fig:latency_direction_score}
\end{figure}

Figure~\ref{fig:latency_direction_score} compares ball direction and score in the two player views. Cloud direction and score disagreement remain zero at every step. Edge direction and score disagreement remain zero during symmetric steps 0--2. Direction disagreement is 0.35\% at asymmetric step 4 and 55.29\% at step 5. Score disagreement remains zero through step 4 and reaches 74.50\% at step 5. Severe asymmetric latency therefore causes the Edge players to see different ball movements and scores.

\subsection{Jitter Results}
\begin{figure}[h]
\centering
\includegraphics[width=0.85\linewidth]{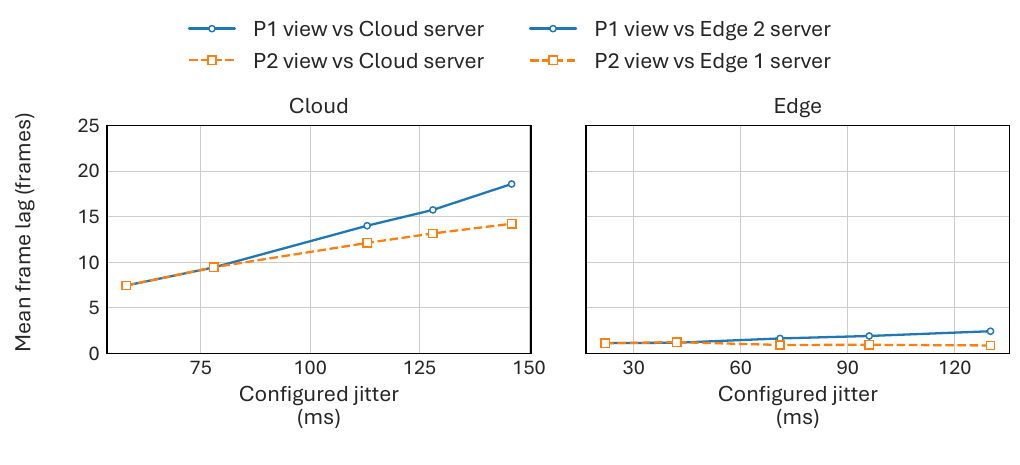}
\caption{Frame lag under configured jitter.}
\label{fig:jitter_framelag}
\end{figure}

\paragraph{Frame lag}
Figure~\ref{fig:jitter_framelag} shows that Cloud P1 frame lag rises from 7.45 to 18.59 frames and Cloud P2 from 7.45 to 14.23 frames. Edge P1 rises from 1.13 to 2.43 frames, while Edge P2 remains near one frame. P1 and P2 are similar during symmetric steps 0--2. From asymmetric step 3, the more impaired P1 falls further behind in both architectures.

\begin{figure}[h]
\centering
\includegraphics[width=0.85\linewidth]{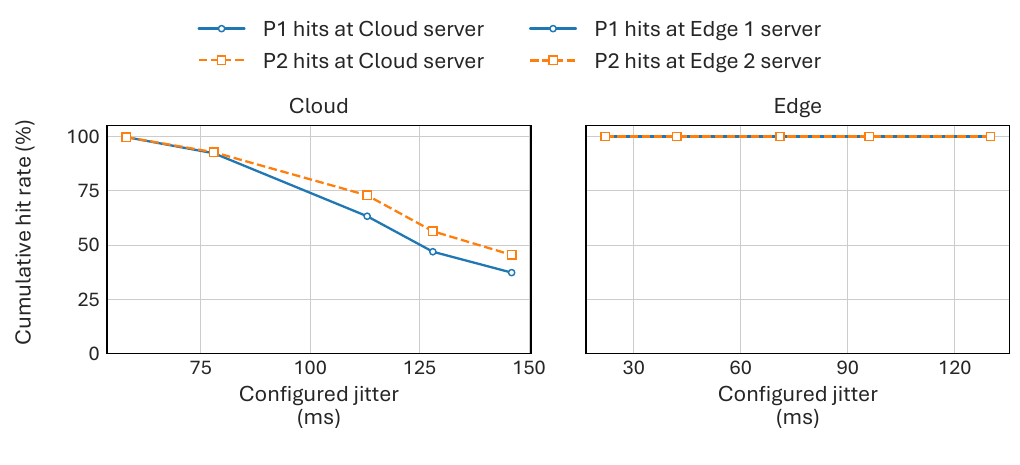}
\caption{Cumulative hit rate under configured jitter.}
\label{fig:jitter_hitrate}
\end{figure}

\paragraph{Paddle hit rate}
Figure~\ref{fig:jitter_hitrate} shows that Cloud hit rate falls from 99.65\% to 37.23\% for P1 and 45.39\% for P2. The more impaired Cloud P1 ends 8.16 percentage points below P2. Both Edge players remain at 100\%. Thus, asymmetric jitter separates the Cloud hit rates but does not reduce either Edge hit rate.

\paragraph{Consistency between player views}
Figure~\ref{fig:paddle_position_disagreement} shows zero paddle position difference for both Cloud players at all plotted jitter steps. The Edge P1 difference ranges from 0.17 to 0.25 pixels. The Edge P2 difference ranges from 0.16 to 0.29 pixels. Ball direction disagreement is 0\% in both architectures. Score disagreement is also 0\% in both architectures. The small recorded Edge paddle differences therefore occur alongside matching ball directions and scores, including under asymmetric jitter.

\subsection{Throughput Test Results}
This phase requests symmetric throughput settings from 8 to 68 Mbps. It does not test a P1 heavy path.

\paragraph{Frame lag}
Cloud P1 and P2 frame lag remains between 6.49 and 6.72 frames. Edge P1 and P2 remain between 1.15 and 1.22 frames. The players therefore experience stable frame lag throughout this phase.

\paragraph{Paddle hit rate}
Cloud P1 hit rate remains between 98.94\% and 99.53\%. Cloud P2 remains between 99.77\% and 100\%. Both Edge players remain at 100\%. The players, therefore, return almost every ball throughout this phase.

\paragraph{Consistency between player views}
Figure~\ref{fig:paddle_position_disagreement} shows zero paddle position difference for both Cloud players at all plotted throughput steps. The Edge P1 difference ranges from 0.21 to 0.30 pixels. The Edge P2 difference ranges from 0.23 to 0.27 pixels. Ball direction disagreement is 0\% in both architectures. Score disagreement is also 0\% in both architectures. The recorded ball directions and scores therefore match throughout this phase, while Edge paddle differences remain below one pixel.

\section{Conclusions and Possible Future Work}
In this paper, we have explained the challenges of having multi-party online gamers playing across different access points. To address these challenges, we investigated Cloud and distributed Edge gaming using Pong in AdvantEDGE, and our preliminary results show that \ac{MEC} can support low-latency, online gaming experiences. We do this by utilizing the platform's mobility management for state handover and distributing game logic across Edge nodes. Mobility is examined in a separate feasibility demonstration. The demonstration does not quantify handover interruption.

The architecture comparison shows where distributed Edge processing can help players. As latency and jitter increase, Edge maintains lower recorded frame lag and higher paddle hit rates than Cloud. Under severe asymmetric latency, however, the two Edge browsers record different ball directions and scores. The corresponding Cloud states remain consistent. These findings show that successful ball returns alone do not establish that the players receive a consistent game. Synchronization between Edge servers therefore remains an important challenge.

As a first step, the results are promising for enabling next-generation, immersive mobile gaming. Several challenges still remain, such as authority management, state synchronization, and scaling to more complex, large-scale deployments. To address these challenges, future work should refine Edge input synchronization. The evaluation should measure game speed alongside frame lag and compare the players' views at the same time.

\section*{Acknowledgments}
The authors thank InterDigital and the AdvantEDGE development team for creating and maintaining the open-source emulation platform used in this study.

\bibliographystyle{IEEEtran}      
\bibliography{IEEEabrv,biblio} 

\appendices
\section{List of Acronyms}
\label{app:acronyms}
\begin{acronym}[ETSI]
    \acro{API}{Application Programming Interface}
    \acro{B5G}{Beyond-5G}
    \acro{ETSI}{European Telecommunication Standards Institute}
    \acro{MEC}{Multi-access Edge Computing}
    \acro{UE}{User Equipment}
    \acro{POA}{Point of Access}
    \acro{RTT}{Round Trip Time}
    \acro{UPF}{User Plane Function}
    \acro{VNF}{Virtual Network Function}
\end{acronym}

\end{document}